\documentclass[conference,a4paper]{IEEEtran}
\IEEEoverridecommandlockouts
\usepackage{cite}
\usepackage{amsmath,amssymb}
\usepackage{graphicx}
\usepackage{booktabs}
\usepackage{xcolor}
\usepackage{siunitx}
\usepackage{tikz}
\usepackage{glossaries}
\usepackage[utf8]{inputenc}
\usetikzlibrary{arrows.meta,positioning,calc,fit,backgrounds}
\usepackage[caption=false,font=footnotesize,labelformat=simple]{subfig}

\DeclareSIUnit\dBi{dBi}
\DeclareSIUnit\dBm{dBm}
\DeclareSIUnit\sps{sps}
\newcommand{\TODO}[1]{\textcolor{red}{\textbf{[#1]}}}
\newcommand{\mycomment}[1]{}
\newacronym{lwa}{LWA}{Leaky-Wave Antenna}
\newacronym{ofdm}{OFDM}{Orthogonal Frequency-Division Multiplexing}
\newacronym{cots}{CoTS}{Commercial off-The-Shelf}
\newacronym{vna}{VNA}{Vector Network Analyzer}
\newacronym{evm}{EVM}{Error Vector Magnitude}
\newacronym{ai}{AI}{Artificial Intelligence}
\newacronym{sdr}{SDR}{Software Defined Radio}
\newacronym{lna}{LNA}{Low-Noise Amplifier}
\newacronym{qam}{QAM}{Quadrature Amplitude Modulation}
\newacronym{snr}{SNR}{Signal-to-Noise Ratio}
\newacronym{sinr}{SINR}{Signal-to-Interference Ratio}
\newacronym{if}{IF}{Intermediate Frequency}
\newacronym{ota}{OTA}{Over-the-Air}
\newacronym{nf}{NF}{Noise Figure}
\newacronym{rms}{RMS}{Root-Mean-Squared}

\begin{document}

\title{Phased Array Antenna enabled Beamsteering in Full-Chain FR3 Testbed}

\author{\IEEEauthorblockN{Pratik Vadher, \"{O}mer Faruk Yurtseven, and Haris Ga\v{c}anin, \IEEEmembership{Fellow,~IEEE}}
\IEEEauthorblockA{Chair for Distributed Signal Processing, RWTH Aachen University, Aachen, Germany\\
Email: \{pratik.vadher, yurtseven, harisg\}@dsp.rwth-aachen.de}}

\maketitle

\begin{abstract}
The upper mid-band (FR3, \SIrange{7}{24}{\giga\hertz}) is a leading candidate for the proposed 6G, yet reported end-to-end hardware either relies on commercial antenna modules or is an isolated antenna design. In the current work, we present a complete operational \SI{10}{\giga\hertz} transmitter--receiver link combining a commercial off-the-shelf frequency conversion and beamforming with in-house designed and fabricated microstrip patch antenna array implemented on Rogers RO3003. A $1\times4$ array driven by a four-channel beamformer provides a simulated realized gain of \SI{12.06}{\dBi} at broadside and \SI{10.90}{\dBi} when steered to $\pm\ang{40}$. A cascade model of the full transmit/receive chain is tested for over-the-air 16-\gls{qam} \gls{ofdm} with live beam steering to two spatially separated receivers achieves \gls{rms} \gls{evm} of \SIrange{9.5}{10}{\percent}.
\end{abstract}


% =====================================================================
\section{Introduction}
Emerging applications such as extended reality \cite{binshafi_nextgen_aiot}, distributed edge computing and \gls{ai}-native networking~\cite{gacanin2026artificial} are expected to drive a sustained increase in data-rate requirements. Meeting them calls for wider bandwidths, which in turn places stringent demands on the radio hardware, including the RF Front-End, the beamforming arrays and the transmit/receive (Tx/Rx) chain. Recent studies by 3GPP~\cite{tr38820} identify the upper mid-band (FR3, \SIrange{7}{24}{\giga\hertz}), offers wider bandwidth than sub-\SI{6}{\giga\hertz} bands and better coverage than mmWave bands~\cite{kang2024,cui2023}. Parts of it, \SIrange{7.125}{8.4}{\giga\hertz} and \SIrange{14.8}{15.35}{\giga\hertz}, are being considered for IMT identification at WRC-27~\cite{itu_res256}. 

Propagation in this band is well characterised~\cite{shakya_inf}, and several research test-beds have been proposed: wideband FR3 software-defined radios with generic antennas~\cite{piradio,nyu_fh, collmann20266g}, commercial beamformer boards with fixed on-board arrays, and mm-wave software-defined radios built on commercial antenna modules~\cite{sivers}, however, there is a distinct lack of detailed investigation in which the antennas are designed and fabricated in-house, performance characterised, and then validated inside a working Tx/Rx chain. To ensure proper coverage and high data rates, beamforming becomes an essential part. It can be achieved using phased array antennas \cite{yalcinkaya20264x4}, mechanically moving directional antennas, or through dispersion i.e. \glspl{lwa}~\cite{vadher2026frequency}. Phased-array antennas, in particular, are advantageous since the beam can be electronically steered by feeding the individual elements of the array with progressive delays using a beamformer.

This paper reports a full Tx/Rx link with beamforming at \SI{10}{\giga\hertz} firmly between the two tentative FR3 bands. The contributions of the paper are:
\begin{enumerate}
\item We designed, fabricated and measured an in-house $1\times4$ transmit patch array and $1\times1$ receive patch antennas implemented on Rogers RO3003, with measured matching, simulated steered patterns and measured mutual coupling and active reflection coefficient (Section~\ref{sec:ant});
\mycomment{\item a cascade model of the complete chain that predicts \TODO{NO LINK BUDGET} received power, SNR and EVM, including the interconnect losses between every block (Section~\ref{sec:lb});}
\item We implemented \gls{ota} Tx/Rx chain with 16-\gls{qam} \gls{ofdm} and live beam steering towards two spatially separated receivers (Section~\ref{sec:ota}).
\end{enumerate}

% =====================================================================
\section{System Architecture}\label{sec:sys}
% needs in the preamble:  \usetikzlibrary{arrows.meta,positioning,calc,fit,backgrounds}
% needs in the preamble:  \usetikzlibrary{arrows.meta,positioning,calc,fit,backgrounds}
% needs in the preamble:  \usetikzlibrary{arrows.meta,positioning,calc,fit,backgrounds}
\begin{figure}[t]
\centering
\begin{tikzpicture}[font=\scriptsize, >=Latex, node distance=11mm,
  blk/.style={draw, rounded corners=1pt, minimum height=6.5mm, minimum width=9mm, align=center, fill=gray!8, inner sep=2pt},
  ant/.style={draw, fill=blue!15, minimum width=2.2mm, minimum height=2.2mm, inner sep=0},
  lab/.style={inner sep=1pt},
  grp/.style={draw, densely dotted, thick, rounded corners=2pt, inner sep=1.4mm},
  grplab/.style={font=\scriptsize\bfseries, inner sep=1pt}]
% ---------------- transmitter: chain on top, array below the beamformer, broadside pointing down
\coordinate (ap) at (0,0);
\node[blk] (bf) at (0,1.15) {Beam-\\former};
\node[blk, left=of bf] (u1) {Mixer\\$\uparrow$};
\node[blk, left=of u1] (p1) {SDR\\TX};
\draw[->] (p1) -- node[above, lab]{\SI{3}{\giga\hertz}} (u1);
\draw[->] (u1) -- node[above, lab]{\SI{10}{\giga\hertz}} (bf);
\foreach \i in {0,1,2,3} {
  \node[ant] (e\i) at ($(ap)+(-0.45+\i*0.3,0)$) {};
  \draw[->] (bf.south) -- (e\i.north);
}
\node[lab, anchor=east] (txa) at ($(e0.west)+(-0.1,0.12)$) {$1{\times}4$ array};
\node[lab, anchor=east] (txb) at ($(e0.west)+(-0.1,-0.16)$) {$\Delta\varphi$ per element};
\node[lab, text=gray, below=0.5mm of u1] (lo1) {LO \SI{7}{\giga\hertz}};
% ---------------- receivers (not to scale): RX1 at broadside, RX2 at 40 degrees
\node[ant, fill=orange!25] (r2) at ($(ap)+(-130:2.48)$) {};   % 1.9 below the array, 40 deg off broadside
\node[ant, fill=orange!25] (r1) at ($(ap)+(0,-3.55)$) {};
\foreach \k in {1,2} {
  \node[blk, left=6mm of r\k] (ln\k) {LNA};
  \node[blk, left=of ln\k] (m\k) {Mixer\\$\downarrow$};
  \node[blk, left=of m\k] (s\k) {SDR\\RX};
  \draw[->] (r\k.west) -- (ln\k.east);
  \draw[->] (ln\k) -- node[above, lab]{\SI{10}{\giga\hertz}} (m\k);
  \draw[->] (m\k) -- node[above, lab]{\SI{3}{\giga\hertz}} (s\k);
  \node[lab, text=gray, below=0.5mm of m\k] (lo2\k) {LO \SI{7}{\giga\hertz}};
}
% ---------------- air path
\draw[dashed, gray] (ap) -- node[right, lab, text=black, pos=0.62]{\SI{3}{\metre}} (r1.north);
\draw[dashed, gray] (ap) -- node[above left, lab, text=black, pos=0.75]{\SI{3}{\metre}} (r2.north east);
\draw[<->, thick, blue!60!black] ($(ap)+(-86:1.3)$) arc (-86:-134:1.3);
\node[lab, text=blue!60!black, anchor=north west, align=left] at ($(ap)+(0.12,-1.05)$) {live beam\\steering};
% ---------------- group overlays and beam lobes, behind the blocks
\begin{scope}[on background layer]
\node[grp, draw=blue!60!black, fill=blue!8, fit=(p1)(u1)(bf)(e0)(e3)(txa)(txb)(lo1)] (tx) {};
\node[grp, draw=red!55!black, fill=pink!35, fit=(r2)(ln2)(m2)(s2)(lo22)] (rx2) {};
\node[grp, draw=red!55!black, fill=pink!35, fit=(r1)(ln1)(m1)(s1)(lo21)] (rx1) {};
\fill[blue!25, rotate around={-90:(ap)}]  ($(ap)+(0.62,0)$) ellipse (0.62 and 0.16);
\fill[blue!25, rotate around={-130:(ap)}] ($(ap)+(0.62,0)$) ellipse (0.62 and 0.16);
\end{scope}
\node[grplab, text=blue!60!black, above=0.3mm of tx.north] {Transmitter};
\node[grplab, text=red!55!black, above=0.3mm of rx2.north west, anchor=south west] {Receiver 2, $\theta\approx\ang{40}$};
\node[grplab, text=red!55!black, below=0.3mm of rx1.south east, anchor=north east] {Receiver 1, $\theta\approx\ang{0}$};
\end{tikzpicture}
\caption{End-to-end FR3 link: the transmitter steers its beam between two spatially separated receivers, both \SI{3}{\metre} from the array (geometry not to scale).}
\label{fig:sys}
\end{figure}
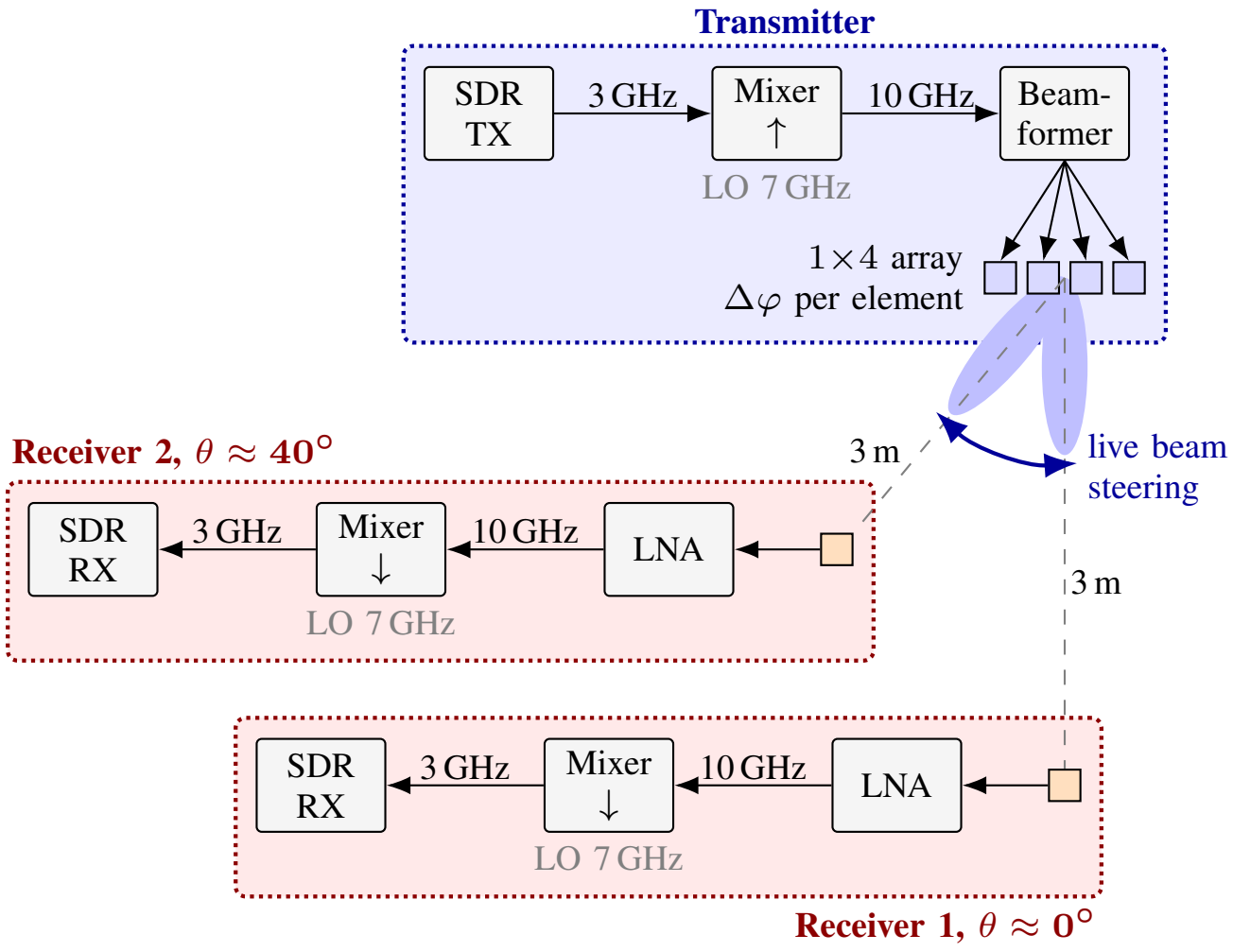

Fig.~\ref{fig:sys} shows the implemented end-to-end FR3 link. On the transmit side an embedded \gls{ofdm} \gls{sdr} transmitter provides the transmit signal with intermediate frequency of \SI{3.0}{\giga\hertz} with a nominal bandwidth of \SI{100}{\mega\hertz}. The \gls{ofdm} system specifications are listed in Table.~\ref{table:ofdm}. The embedded \gls{sdr} was developed in-house at the Chair for Distributed Signal Processing, RWTH Aachen and further details can be found in \cite{11322733}. A cmWave mixer up-converts the transmit signal to \SI{10}{\giga\hertz} with a \SI{7.0}{\giga\hertz} local oscillator, and a phase-shifting beamformer \mycomment{\cite{adar1000}} splits it into four channels with independent phase (\ang{2.8} resolution) and gain control, each feeding one element of the array. Each receiver consists of a singular patch antenna, a \gls{lna} (Gain:~\SI{15}{\decibel}; \gls{nf}:~\SI{2.1}{\decibel}), a second mixer for down-conversion, and the \gls{sdr}. Detailed specifications for the blocks in the chain can be found in Table~\ref{tab:hw}.

The \gls{sdr} receivers performs time and frequency synchronization, carrier frequency offset estimation and correction, pilot-aided channel estimation, frequency domain equaliztion, and \gls{qam} demodulation. The received signal quality of the FR3 link with phased array antenna is assessed by measuring \gls{evm}. 
\begin{table}[t]
\centering
\caption{{OFDM waveform}}
\label{tab:ofdm}
\begin{tabular}{@{}lr@{}}
\toprule
Sampling rate / Bandwidth (BW) & \SI{122.88}{\mega\sps} / \SI{100}{\mega\hertz}\\
FFT size / subcarrier spacing & 1024 / \SI{240}{\kilo\hertz}\\
Cyclic prefix & 72 \\
Active / pilot subcarriers & 832 / 106 \\
Modulation & 16-QAM\\
\bottomrule
\end{tabular}
\label{table:ofdm}
\end{table}

\begin{table}[t]
\centering
\caption{Hardware blocks and parameters used in the model}
\label{tab:hw}
\setlength{\tabcolsep}{4pt}
\begin{tabular}{@{}lll@{}}
\toprule
Block & Part \\
\midrule
Baseband & \gls{if} \SI{100}{\mega\hertz} OFDM;\\
Converter & \SIrange{6}{30}{\giga\hertz} RF; conv.\ loss \SI{10}{\decibel}\\
Beamformer & \SIrange{8}{16}{\giga\hertz}; 4 ch; $\approx$\SI{20}{\decibel}; OP1dB \SI{10}{\dBm}\\
\gls{lna} & \SI{15}{\decibel}; NF \SI{2.1}{\decibel}; OP1dB \SI{14}{\dBm}\\
TX array & $1\times4$ patch, RO3003\\
RX head & Singular patch, RO3003\\
\bottomrule
\end{tabular}
\end{table}

% \textit{Baseband.}
% Table~\ref{tab:ofdm} gives the numerology. The two up and down converters and the two Plutos are \TODO{locked to a common \SI{10}{\mega\hertz} reference / free-running}; with free-running oscillators the Pluto's \SI{\pm 25}{ppm} crystal alone can offset the carrier by up to \SI{60}{\kilo\hertz}, several subcarrier spacings, so carrier-frequency-offset correction is essential.

% =====================================================================
\section{Antenna Design}\label{sec:ant}

\subsection{Patch Antenna Design}
\begin{figure}[t]
\centering
\begin{minipage}[c]{0.4\columnwidth}
  \centering
  \includegraphics[width=\linewidth]{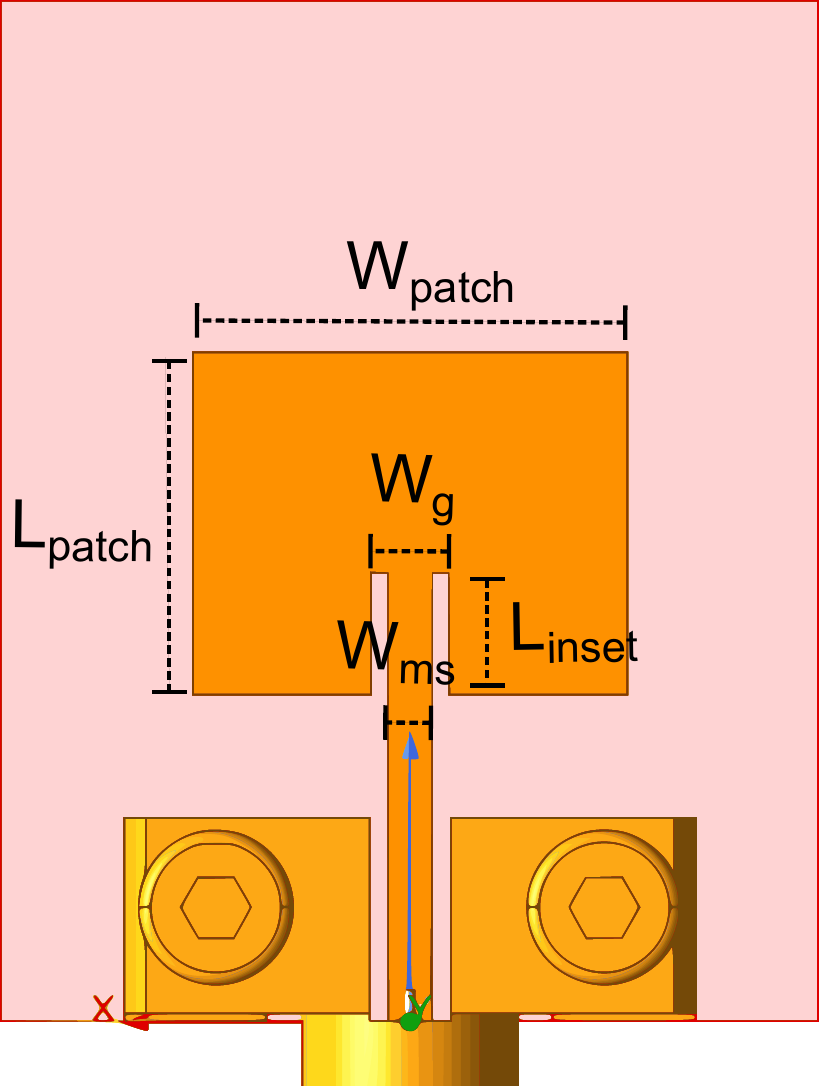}
\end{minipage}
\begin{minipage}[c]{0.50\columnwidth}
  \centering
  \renewcommand{\arraystretch}{1.15}
  \begin{tabular}{@{}lr@{}}
  \toprule
  Parameter & Value\\
  \midrule
  $W_\mathrm{patch}$ & \SI{10.61}{\milli\metre}\\
  $L_\mathrm{patch}$ & \SI{8.4}{\milli\metre}\\
  $L_\mathrm{inset}$ & \SI{2.975}{\milli\metre}\\
  $W_\mathrm{g}$     & \SI{1.9}{\milli\metre}\\
  $W_\mathrm{ms}$    & \SI{1.1}{\milli\metre}\\
  \bottomrule
  \end{tabular}
\end{minipage}
\caption{Inset-fed patch on RO3003 ($h=\SI{0.508}{\milli\metre}$) and its dimensions}
\label{fig:singlepatch}
\end{figure}

The radiating element is an inset-fed microstrip patch on Rogers RO3003 ($\varepsilon_r=3.0$, $h=\SI{0.508}{\milli\metre}$, tan$\delta~=~0.0010$). The dimensions of the singular patch are calculated by transmission-line model of the microstrip patch antennas \cite{balanis} and then optimized using full-wave simulations. The dimensions of the patch are shown in Fig.~\ref{fig:singlepatch}. Each receiver uses a singular patch antenna. 

\begin{figure}[t]
    \centering
    \includegraphics[width=1\columnwidth]{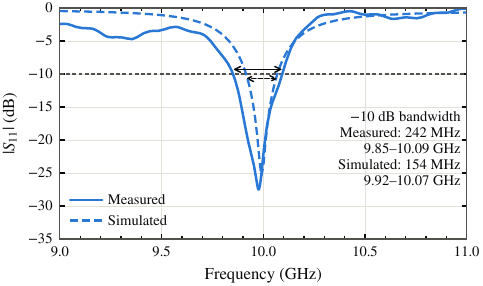}
    \caption{Measured (solid) and simulated (dashed) $|S_{11}|$ of a single RO3003 patch. The measured patch has a coating and is referred to its SMA connector}
    \label{fig:s11}
\end{figure}

The measured and simulated $|S_{11}|,|S_{21}|$ are single patch are shown in Fig.~\ref{fig:s11}. The shift in performance from simulations to measurements can be attributed to the edge-launch connector and the tolerance on $\varepsilon_r$ and on the milled patch length. The simulated radiation and total efficiency is 0.9 and 0.84 respectively at the design frequency. At broadside, the cross-polar level is \SI{70}{\decibel} below the co-polar realized gain (\SI{12}{\dBi} versus \SI{-58}{\dBi}).

\subsection{Transmit array}
\begin{figure*}[t]
\centering
{%
  \includegraphics[width=0.33\textwidth]{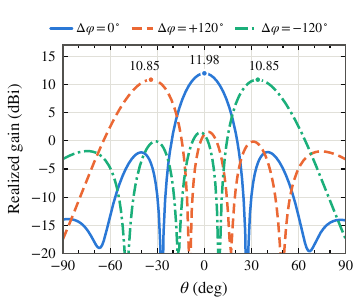}\label{fig:pat}}\hfill
{%
  \includegraphics[width=0.25\textwidth,height=5.0cm,keepaspectratio]{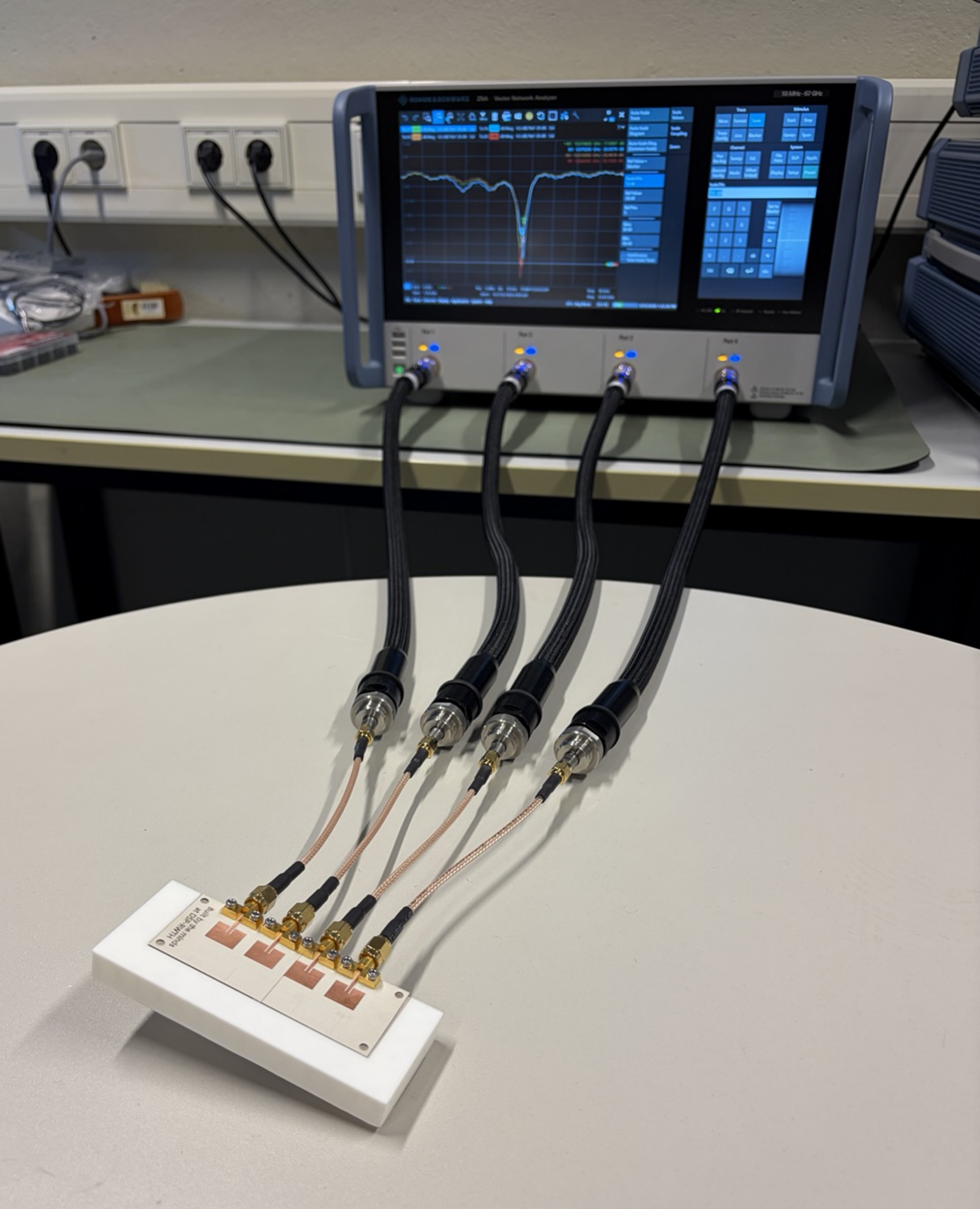}\label{fig:measuresetup}}\hfill
{%
  \includegraphics[width=0.40\textwidth]{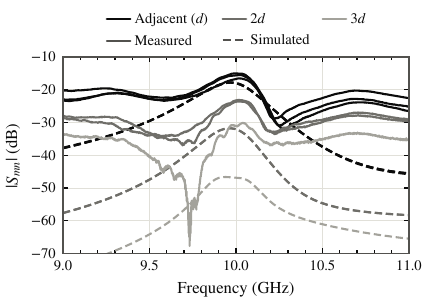}\label{fig:cpl}}
\caption{The $1\times4$ array: (a) simulated realized gain in the steering plane (elevation) for three progressive phases, (b) measurement with a four-port \acrshort{vna} and (c) measured (solid) and simulated (dashed) mutual coupling between elements $d$, $2d$ and $3d$ apart.}
\label{fig:array}
\end{figure*}

Four single patch elements are placed along one axis with spacing $d=\SI{15}{\milli\metre}$ to create a phased array. Each element has its own port so that the beamformer sets its amplitude and phase. With a progressive phase $\Delta\varphi$ between neighboring elements, the beam points where the array factor
\begin{equation}
AF(\theta)=\frac{\sin\!\big(N(kd\sin\theta+\Delta\varphi)/2\big)}{N\sin\!\big((kd\sin\theta+\Delta\varphi)/2\big)}
\end{equation}
peaks~\cite{balanis}. Fig.~\ref{fig:pat} shows the steering-plane cuts. The simulated realized gain in the elevation plane is \SI{11.98}{\dBi} at broadside and \SI{10.85}{\dBi} for $\Delta\varphi=\pm\ang{120}$, steered to $\theta=\mp\ang{34}$: a scan loss of \SI{1.16}{\decibel}, which a $\cos^{p}\theta$ element pattern with $p=1.35$ reproduces.

\begin{figure}
    \centering
    \includegraphics[width=0.85\columnwidth]{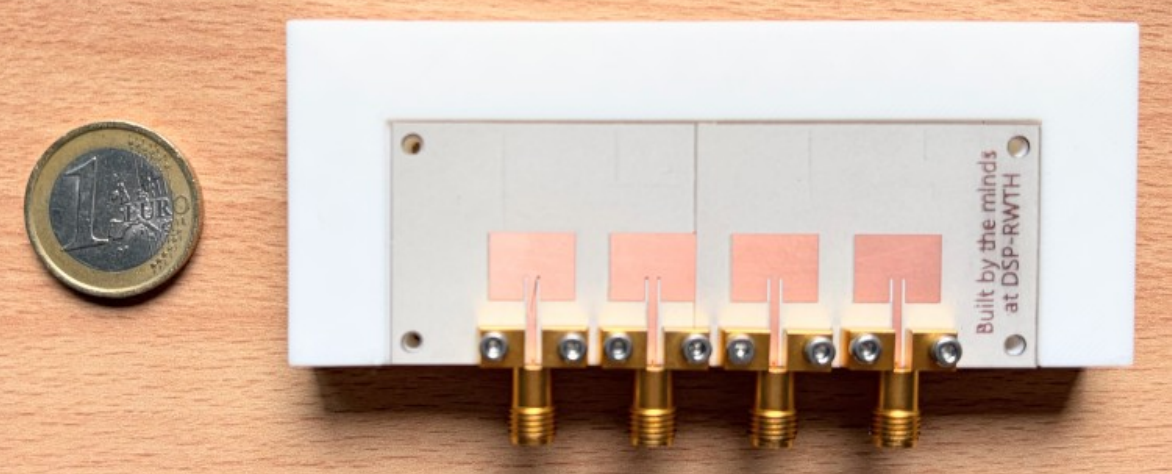}
    \caption{Fabricated 4$\times$1 phased array transmit patch antenna}
    \label{fig:placeholder}
\end{figure}

% preamble: \usepackage[caption=false,font=footnotesize]{subfig}

\begin{figure*}[t]
\centering
\subfloat[$\Delta\varphi=\ang{0}$]{%
  \includegraphics[width=0.325\textwidth]{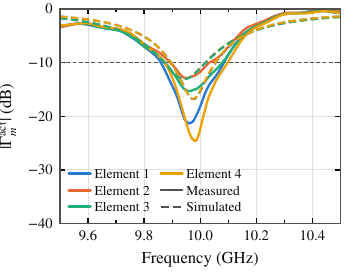}\label{fig:arc0}}\hfill
\subfloat[$\Delta\varphi=+\ang{120}$]{%
  \includegraphics[width=0.325\textwidth]{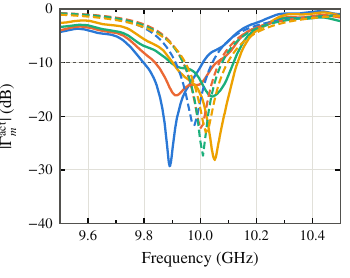}\label{fig:arcp}}\hfill
\subfloat[$\Delta\varphi=-\ang{120}$]{%
  \includegraphics[width=0.325\textwidth]{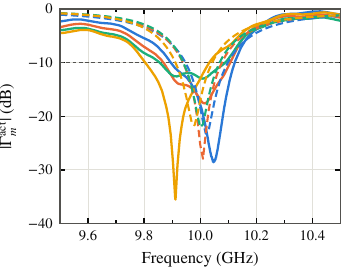}\label{fig:arcm}}
\caption{Measured (solid) and simulated (dashed) active reflection coefficient of each element for three progressive phases}
\label{fig:arc}
\end{figure*}

\begin{figure}[t]
\centering
\includegraphics[width=0.9\columnwidth]{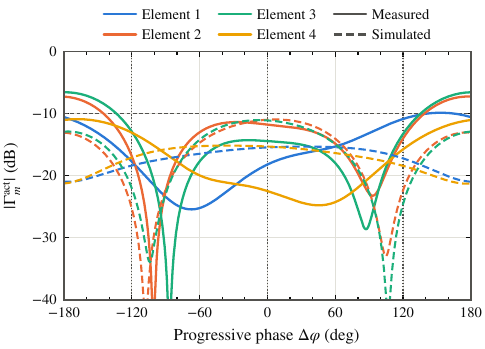}
\caption{Active reflection coefficient of each element at design frequency of \SI{10}{\giga\hertz} against the progressive phase, measured (solid) and simulated (dashed)}
\label{fig:arcphi}
\end{figure} 
% =====================================================================
\begin{figure*}[t]
\centering
\subfloat[OTA validation setup]{%
  \includegraphics[height=7 cm,width=0.9\textwidth,keepaspectratio]{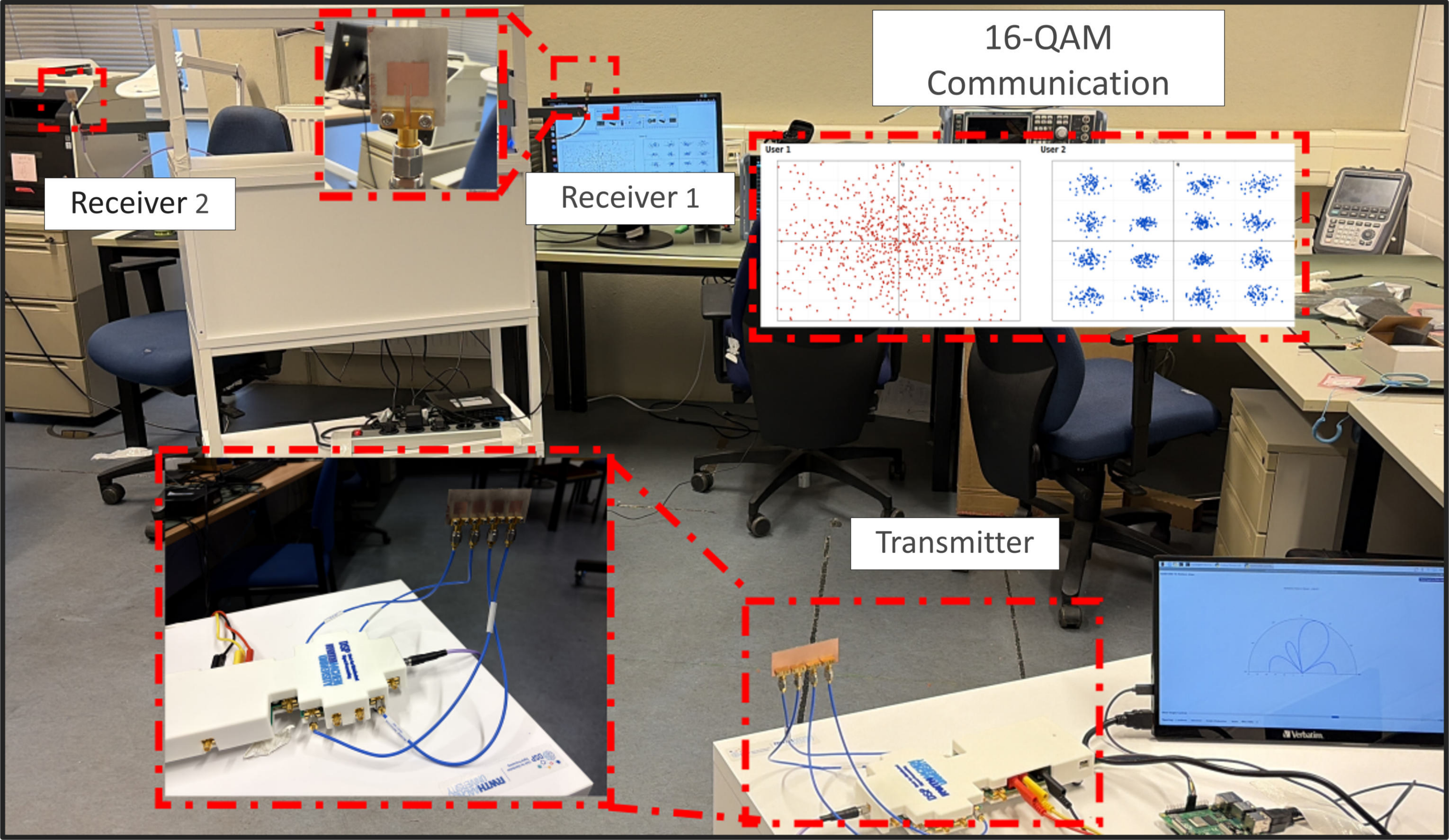}\label{fig:measuresetupdemo}}
\subfloat[Constellation]{%
  \includegraphics[width=0.33\textwidth]{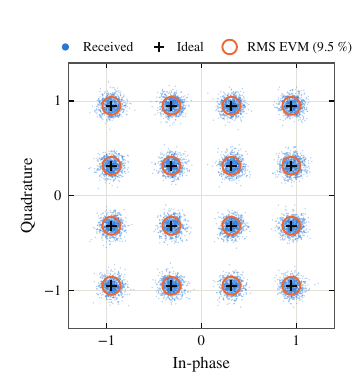}\label{fig:const}}
\caption{Over-the-air validation of the FR3 link: (a) measurement setup and (b) 16-QAM constellation with \SI{9.5}{\percent} RMS (time-averaged) EVM, ideal symbols (crosses) with Gaussian error representative of the measured \SIrange{9.5}{10}{\percent}; the circles show the RMS (time-averaged) EVM around each symbol}
\label{fig:ota}
\end{figure*}

\begin{table}[t]
\centering
\caption{Comparison with related platforms}
\label{tab:cmp}
\setlength{\tabcolsep}{2.5pt}
\begin{tabular}{@{}lllll@{}}
\toprule
 & Band & Array & Antennas & Link shown\\
\midrule
\cite{phaser} & \SIrange{10}{10.5}{\giga\hertz} & 8 el. & on-board & RX beamforming\\
\cite{sivers} & \SIrange{24}{29.5}{\giga\hertz} & 16 el. & commercial & 64-QAM\\
\cite{piradio} & \SIrange{6}{24}{\giga\hertz} & 2 ch. & Vivaldi & sounding\\
This work & \SIrange{9.9}{10.05}{\giga\hertz} & 4 el. & in-house & 16-QAM OFDM, 2 RX\\
\bottomrule
\end{tabular}
\end{table}
\textbf{Coupling:}
Because every element has its own port, coupling between elements changes the impedance each beamformer channel sees as the beam is steered. Mutual coupling is measured from $4\times4$ scattering matrix ($S_{mn}$), while the active reflection coefficient at port $m$ is~\cite{pozar_aep}
\begin{equation}
\Gamma^{\mathrm{act}}_m(\Delta\varphi)=\sum_{n=1}^{4} S_{mn}\,e^{\,j(n-m)\Delta\varphi},
\end{equation}
The measurement setup for the quantites is characterized using a 4-port \gls{vna}, as shown in the Fig.~\ref{fig:measuresetup}. Fig.~\ref{fig:cpl} compares the measurement with simulation, with the elements numbered along the array.

\subsubsection{Mutual Coupling} At \SI{10}{\giga\hertz}, measurements show that adjacent elements couple at \num{-15.0} to \SI{-16.7}{\decibel}, falling to \SI{-23}{\decibel} at $2d$ and \SI{-31}{\decibel} at $3d$ as shown in Fig.~\ref{fig:cpl}(a). While the simulation predicts weaker coupling, \num{-18}, \num{-32} and \SI{-47}{\decibel} at $d$, $2d$ and $3d$ respectively. So the measured coupling is \SIrange{1.3}{2.9}{\decibel} stronger between adjacent elements and \SIrange{8.5}{15.8}{\decibel} stronger further apart.

\subsubsection{Active Reflection Coefficient} The worst element is at \SI{-22}{\decibel} with the other ports terminated in a match; however steering (i.e. all elements excited) raises the reflection for each individual antenna: As shown in Fig.~\ref{fig:cpl}(b)--(d), at $\Delta\varphi=\ang{0}$ the active reflection of the worst element at \SI{-11.0}{\decibel} simulated and \SI{-11.8}{\decibel} measured. At $\pm\ang{120}$ the simulation predicts \num{-17.2} and \SI{-17.1}{\decibel}, \num{6.3} and \SI{4.2}{\decibel} below the measurement, which is consistent with the stronger measured coupling. The band in which all four elements stay below \SI{-10}{\decibel} is nevertheless wider in the measurement in all three cases: \num{140}, \num{107} and \SI{138}{\mega\hertz} against \num{122}, \num{97} and \SI{95}{\mega\hertz} simulated. Fig.~\ref{fig:arcphi} extends the comparison to every progressive phase at \SI{10}{\giga\hertz}. The simulated worst element never exceeds \SI{-10.9}{\decibel}, whereas the measured one stays below \SI{-10}{\decibel} only for $\ang{-134}\le\Delta\varphi\le\ang{135}$, which includes the $\pm\ang{120}$ used here, and reaches \SI{-6.5}{\decibel} near $\pm\ang{180}$.

\section{FR3 Testbed Discussion}\label{sec:ota}
The transmitter and two receivers were placed at a distance of \SI{3}{\metre}, RX angles $\approx\ang{0}$ and \ang{40}, well beyond the \SI{0.24}{\metre} far-field distance of the array, in the indoor lab environment shown in Fig.~\ref{fig:measuresetupdemo}. The beam was steered with the phase-shifting beamformer to vary radiation pattern (Fig.~\ref{fig:pat}) while each receiver demodulated the 16-QAM \gls{ofdm} stream.

Fig.~\ref{fig:const} shows the constellation measured at the receiver. The measured \gls{evm} is \SI{9.5}{\percent} at receiver~1 and \SI{10}{\percent} at receiver~2, and is below the \SI{12.5}{\percent} 3GPP limit for 16-QAM~\cite{ts38104}. Similar works reported in the literature are compared with proposed work in Table~\ref{tab:cmp}.

% =====================================================================
\section{Conclusion}
A complete FR3 link has been built from commercial conversion and beamforming hardware and in-house antennas. Over-the-air 16-QAM OFDM with live beam steering is shown in the paper. The converters and beamformer can be retuned to the \SIrange{7.125}{8.4}{\giga\hertz} and \SIrange{14.8}{15.35}{\giga\hertz} WRC-27 candidate bands. Future works will involve work on designing antenna with wider bandwidth and larger arrays with lower mutual coupling. Detailed analyses of link budget (\gls{snr}, \gls{sinr}) will be presented at the conference.

\section*{Acknowledgment}
This work was partly funded by the German Federal Ministry of Research, Technology and Space (BMFTR) under 6GEM+ Transfer Hub (16KIS2409K), GEM-X project (16KISS004K). The authors would also like to thank Mohsen Pourghasemian and Han Guang for their contribution towards SDR integration, Firooz Saghezchi and Fahd Al-Seba'ey for their contribution during various stages of development duuring the project.

\bibliographystyle{IEEEtran}
\bibliography{refs}

@article{binshafi_nextgen_aiot,
  author  = {Bin Shafi, Mohammad and Bayrakdar, {\"O}mer Deniz and Ga{\v{c}}anin, Haris},
  title   = {Next-Generation Communications, Computing and Sensing for Industrial Artificial-Intelligence-of-Things: Challenges, Emerging Technologies and Use Case Study},
  journal = {IEICE Trans. Commun.},
  year    = {2025},
  note    = {Invited paper}
}

@article{gacanin2026artificial,
  author  = {Ga{\v{c}}anin, Haris},
  title   = {Artificial Intelligence-Programmable Wireless Connectivity: Challenges and Research Directions Toward Interactive and Immersive Industry},
  journal = {IEEE Veh. Technol. Mag.},
  volume  = {21},
  number  = {2},
  pages   = {78--88},
  month   = jun,
  year    = {2026},
  doi     = {10.1109/MVT.2026.3680474}
}

@techreport{tr38820,
  author      = {{3GPP}},
  title       = {Study on the 7--24\,{GHz} frequency range for {NR}},
  institution = {3rd Generation Partnership Project (3GPP)},
  address     = {Sophia Antipolis, France},
  type        = {Technical Report},
  number      = {TR~38.820},
  note        = {V16.1.0, Release~16},
  month       = mar,
  year        = {2021}
}

@misc{itu_res256,
  author       = {{ITU-R}},
  title        = {Resolution 256 ({WRC-23})},
  howpublished = {World Radiocommunication Conf. (WRC-23), Dubai, UAE; WRC-27 agenda item 1.7},
  year         = {2023}
}

@article{kang2024,
  author  = {Kang, Seongjoon and others},
  title   = {Cellular Wireless Networks in the Upper Mid-Band},
  journal = {IEEE Open J. Commun. Soc.},
  volume  = {5},
  pages   = {2058--2075},
  year    = {2024}
}

@inproceedings{cui2023,
  author    = {Cui, Zhuangzhuang and Zhang, Peize and Pollin, Sofie},
  title     = {{6G} Wireless Communications in 7--24\,{GHz} Band: Opportunities, Techniques, and Challenges},
  booktitle = {Proc. IEEE Int. Symp. Dyn. Spectr. Access Netw. (DySPAN)},
  pages     = {1--8},
  year      = {2025},
  doi       = {10.1109/DySPAN64764.2025.11115934}
}

@misc{shakya_inf,
  author       = {Ying, Mingjun and Shakya, Dipankar and Rappaport, Theodore S. and Ma, Peijie and Wang, Yanbo and Al-Wazani, Idris and Wu, Yanze and Poddar, Hitesh},
  title        = {Upper Mid-Band Channel Measurements and Characterization at 6.75\,{GHz} {FR1(C)} and 16.95\,{GHz} {FR3} in an Indoor Factory Scenario},
  howpublished = {arXiv:2411.03565},
  year         = {2024}
}

@inproceedings{piradio,
  author    = {Bomfin, Roberto and Rasteh, Ali and Kim, Minje and Park, Hyeongjun and Guo, Hao and Lee, Hyeongtaek and Mezzavilla, Marco and Rangan, Sundeep and Choi, Junil and Chafii, Marwa},
  title     = {Multi-Band Integrated Sensing and Communication Channel Measurements in the {FR3}},
  booktitle = {Proc. IEEE Int. Conf. Commun. (ICC)},
  pages     = {1--6},
  year      = {2026},
  doi       = {10.1109/ICC59461.2026.11587310}
}

@inproceedings{nyu_fh,
  author    = {Mezzavilla, Marco and Dhananjay, Aditya and Zappe, Michael and Rangan, Sundeep},
  title     = {A Frequency Hopping Software-Defined Radio Platform for Communications and Sensing in the Upper Mid-Band},
  booktitle = {Proc. IEEE Int. Workshop Signal Process. Adv. Wireless Commun. (SPAWC)},
  pages     = {611--615},
  year      = {2024},
  doi       = {10.1109/SPAWC60668.2024.10694319}
}

@inproceedings{sivers,
  author    = {Ganesh, Ashwini Pondeycherry and Perre, Anthony and {\c{S}}ahin, Alphan and Guvenc, {\.I}smail and Floyd, Brian A.},
  title     = {A {mmWave} Software-Defined Array Platform for Wireless Experimentation at 24--29.5\,{GHz}},
  booktitle = {Proc. IEEE Mil. Commun. Conf. (MILCOM)},
  pages     = {1--6},
  year      = {2024},
  doi       = {10.1109/MILCOM61039.2024.10773829}
}

@inproceedings{collmann20266g,
  author    = {Collmann, C. and others},
  title     = {{6G} Test Platform: Real-Time Transmission with a Flexible Transceiver},
  booktitle = {Proc. IEEE Veh. Technol. Conf. (VTC)},
  year      = {2026}
}

@misc{phaser,
  author       = {{Analog Devices}},
  title        = {{CN0566}: Phased Array ({Phaser}) Development Platform},
  howpublished = {Circuit Note}
}

@inproceedings{yalcinkaya20264x4,
  author    = {Yalcinkaya, M. T. and Dallmann, T. and Sen, P. and Fettweis, G. P.},
  title     = {A 4$\times$4 {ISAC} Antenna Array for Communication and Radar {MIMO} Operations},
  booktitle = {Proc. Eur. Conf. Antennas Propag. (EuCAP)},
  pages     = {1--5},
  year      = {2026}
}

@article{vadher2026frequency,
  author  = {Vadher, Pratik and others},
  title   = {Frequency Scanning Leaky Wave Antenna for {V}-Band Conformal Applications},
  journal = {IEEE Trans. Antennas Propag.},
  volume  = {74},
  number  = {1},
  pages   = {1109--1114},
  month   = jan,
  year    = {2026},
  doi     = {10.1109/TAP.2025.3607162}
}

@book{balanis,
  author    = {Balanis, Constantine A.},
  title     = {Antenna Theory: Analysis and Design},
  edition   = {4th},
  publisher = {Wiley},
  address   = {Hoboken, NJ, USA},
  year      = {2016}
}

@article{pozar_aep,
  author  = {Pozar, David M.},
  title   = {The active element pattern},
  journal = {IEEE Trans. Antennas Propag.},
  volume  = {42},
  number  = {8},
  pages   = {1176--1178},
  month   = aug,
  year    = {1994}
}

@misc{adar1000,
  author       = {{Analog Devices}},
  title        = {{ADAR1000}: 8\,{GHz} to 16\,{GHz}, 4-Channel, {X} Band and {Ku} Band Beamformer},
  howpublished = {Datasheet}
}

@ARTICLE{11322733,
  author={Saghezchi, Firooz B. and Pourghasemian, Mohsen and Ding, Beier and Abdi, Ali and Lee, Bumhee and Baron, Alexander and Shafi, Mohammad Bin and Gacanin, Haris},
  journal={IEICE Transactions on Communications}, 
  title={AI-Native Radio Transceiver Signal Processing for Next-Generation Mobile Communication Systems}, 
  year={2026},
  volume={E109-B},
  number={4},
  pages={555-572},
  doi={10.23919/transcom.2025SCI0002}}

@techreport{ts38104,
  author      = {{3GPP}},
  title       = {{NR}; Base Station ({BS}) radio transmission and reception},
  institution = {3rd Generation Partnership Project (3GPP)},
  address     = {Sophia Antipolis, France},
  type        = {Technical Specification},
  number      = {TS~38.104}
}
\end{document}